\documentclass[pdflatex,mathphys-num]{jnl}% Math and Physical Sciences Numbered Reference Style

\usepackage{graphicx}%
\usepackage{multirow}%
\usepackage{amsmath,amssymb,amsfonts}%
\usepackage{amsthm}%
\usepackage{mathrsfs}%
\usepackage[title]{appendix}%
\usepackage{xcolor}%
\usepackage{textcomp}%
\usepackage{manyfoot}%
\usepackage{booktabs}%
\usepackage{caption}
\usepackage{listings}%
\usepackage{bm}
\usepackage{tikz}
\definecolor{plotcolor23}{rgb}{0.40000,0.10000,0.90000}
\definecolor{plotcolor24}{rgb}{1.00000,0.10000,0.30000}
\DeclareRobustCommand{\cylmarker}{%
\tikz[baseline=-0.6ex]\draw[plotcolor24, line width=1.4pt] (0,0) circle (0.8pt);%
}
\DeclareRobustCommand{\tormarker}{%
\tikz[baseline=-0.6ex]\draw[plotcolor23, line width=2.2pt]
(0,0.9pt) -- (0.6pt,0) -- (0,-0.9pt) -- (-0.6pt,0) -- cycle;%
}

\theoremstyle{thmstyleone}%
\theoremstyle{thmstyletwo}%

\theoremstyle{thmstylethree}%

\begin{document}

\title{General Boundary-Engineering Framework for the Synthesis of Resonant Open Cavities}

\author*[1]{\fnm{Pietro} \sur{Brugnolo}}\email{pietro.brugnolo@eit.lth.se}

\author[2]{\fnm{Rasmus} \sur{E. Jacobsen}}\email{rajac@space.dtu.dk}

\author[2]{\fnm{Samel} \sur{Arslanagić}}\email{sar@space.dtu.dk}

\author[1]{\fnm{Mats} \sur{Gustafsson}}\email{mats.gustafsson@eit.lth.se}

\affil*[1]{\orgdiv{Department of Electrical and Information Technology}, \orgname{Lund University}, \orgaddress{\street{Ole Römers väg 3}, \city{Lund}, \postcode{223 63}, \country{Sweden}}}

\affil[2]{\orgdiv{Department of Space Research and Space Technology}, \orgname{Technical University of Denmark}, \orgaddress{\street{Ørsteds Plads}, \city{Lyngby}, \postcode{DK-2800}, \country{Denmark}}}

\abstract{A general boundary-engineering framework for synthesizing resonant open cavities with tailored spectral and modal properties is introduced. Starting from generalized sheet transition conditions, the local surface parameters required to support prescribed resonant field distributions while suppressing coupling to the exterior are derived. Conversely, for prescribed homogeneous and isotropic surface parameters, the supported resonances can be identified through a one-sided impedance-boundary eigenvalue problem. Together, these complementary capabilities establish a framework in which resonances are synthesized through boundary engineering rather than volumetric structuring. The approach is demonstrated across diverse cavity geometries and implemented using all-dielectric metasurfaces at telecommunication wavelengths. The presented structures support quasi-bound states in the continuum with Q-factors close to $10^6$. As cavity resonators are fundamental building blocks of electromagnetic systems, the proposed framework establishes a foundation for a new class of open resonators with tailored spectral and modal characteristics, with applications in filtering, lasing, sensing, extreme light-matter interactions, and 6G technologies across frequencies spanning the microwave to the optical regime.}

\keywords{high-$Q$ resonances, bound states in the continuum, metasurface cavities, all-dielectric metasurfaces, silicon photonics}

\maketitle

%\section{Introduction}\label{sec1}

A resonance of an electromagnetic system can be described as a mode in which energy oscillates between electric and magnetic fields \cite{collin1992foundations}. In an ideal, lossless system, these oscillations can persist forever. Conversely, in open systems, spectral coexistence with radiative modes usually leads to energy loss through radiation, making the realization of high-\textit{Q} resonances nontrivial. At the same time, highly resonant, free-space-accessible localized modes in open systems enable advanced sensing, filtering, lasing, and nonlinear optics, and could become a core paradigm for the development of 6G technologies and beyond \cite{Yu2025}. All of these applications require precise control on the spectral and modal characteristics of resonances. Thus, the capability not only of deriving the resonances of given structures but also of synthesizing structures supporting resonances with prescribed spectral and modal characteristics becomes of pivotal interest.

Bound states in the continuum (BICs) are highly resonant, non-radiative states supported by open structures despite their spectral coexistence with radiative modes \cite{marinica2008bound, hsu2016bound, koshelev2019nonradiating, sadreev2021interference, zografopoulos2023recent, 11364099}. In a Hermitian system, a BIC can be associated with a zero-pole cancellation on the real-frequency axis \cite{Krasnok_19}.  In theory, BICs exhibit infinite Q-factors. In practice, external excitation can occur only by introducing a slight perturbation to the structure ultimately leading to quasi-BICs. Together with unavoidable material losses and fabrication imperfections, this perturbation results in finite Q-factors. BICs are typically found in periodic photonic and plasmonic structures, such as metasurfaces (MSs), as well as in epsilon-near-zero (ENZ) materials \cite{PhysRevLett.121.193903, Kang2023, monticone2014embedded, monticone2018trapping, Azzam2018, PhysRevLett.133.053801, liang2026bound}. Furthermore, BICs have been demonstrated in a variety of single-resonator configurations, including both metallic and dielectric implementations \cite{koshelev2019subwavelength, rybin2017high, odit2021observation, jacobsen2021boundary, jacobsen2023supercavity}, as well as MS cavities \cite{Krasnok_2018, cuesta2020nonscattering, jacobsen2024extreme, brugnolo2025, Brugnolo_laserBICs}. 

Analyzing how BIC-supporting structures are designed provides insight into the current state of knowledge on engineering highly resonant open systems. Usually, the design problem is approached using analytical modeling, parametric tuning, or computational inverse design. In our previous work, we analytically characterized BICs in canonical MS cavities \cite{brugnolo2025, BrugnoloEuCAP2025, Brugnolo_laserBICs}. Typically, BICs are obtained by tuning one or more structural parameters until coupling to radiative modes vanishes \cite{PhysRevLett.121.193903}, while larger design spaces can be explored through computational inverse design \cite{Wang_24, LUO2025112500, Li_2026}.

Despite these advances, the design process of BIC-supporting structures remains largely geometry-driven, relying on parameter tuning or optimization to discover structures supporting the desired resonances. With this in mind, we establish a general boundary-engineering framework for synthesizing BICs in electromagnetic cavities. This framework establishes a general methodology, based on two complementary synthesis methods, for resonant open cavities with boundaries engineered using MSs. First, it enables the synthesis of cavities that support BICs with prescribed spatial field distributions.  Second, it enables the systematic determination of BICs supported by prescribed MS responses in cavities of arbitrary geometry. Together, these complementary capabilities establish a framework in which direct and inverse synthesis methods enable the realization of BICs through engineered boundary conditions rather than discovered through geometric optimization.

\begin{figure}[ht]
\centering
\includegraphics[trim=55pt 55pt 55pt 55pt]{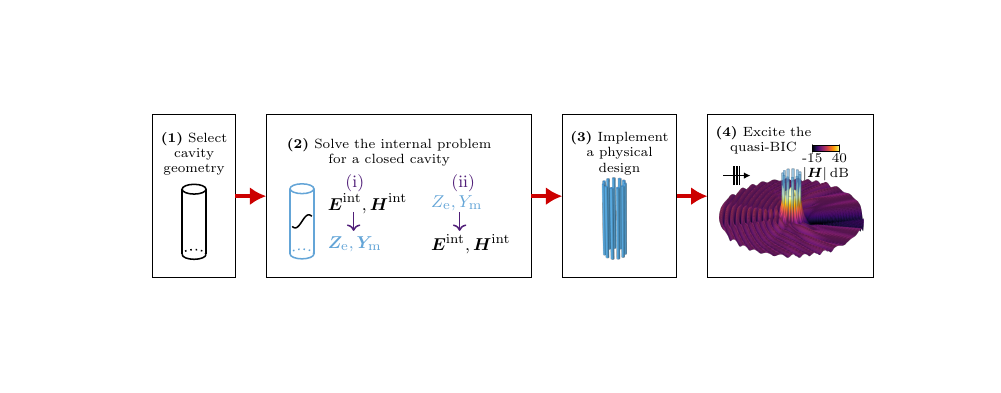}
\caption{Boundary-engineering framework for a resonant open cavity based on two complementary synthesis methods: (i) direct synthesis of the boundary response, in terms of electric surface impedance dyadic $\bm{Z}_\mathrm{e}$ and magnetic surface admittance dyadic $\bm{Y}_\mathrm{m}$, from prescribed resonant fields. (ii) inverse synthesis determining the supported resonant fields from a scalar boundary response specified by the electric surface impedance ${Z}_\mathrm{e}$ and the magnetic surface admittance ${Y}_\mathrm{m}$. Once either method (i) or (ii) has been applied, a suitable physical implementation using MSs is required, followed by excitation of the resonance with a compatible external mode.
 }
    \label{fig:workflow_block_scheme}
\end{figure}

The framework is illustrated in Fig.~\ref{fig:workflow_block_scheme}. After selecting the cavity geometry \textbf{(1)}, the external radiative fields are decoupled and only the internal closed-cavity problem is considered \textbf{(2)}. This internal problem is solved by either a direct synthesis method, synthesizing the MS response required to support a chosen field distribution  (i) or by an inverse synthesis method, identifying the resonances associated with a chosen MS response (ii). The resulting response is then physically implemented using a suitable MS \textbf{(3)}, where a slight unavoidable detuning from the ideal closed-cavity condition introduces weak coupling to the exterior, enabling the excitation of a quasi-BIC by a compatible incident mode \textbf{(4)}.

The paper is structured as follows: The first section presents the direct synthesis method, which determines the sheet response required to support a BIC with a prescribed field distribution. The second introduces the inverse synthesis method, based on a one-sided impedance boundary condition (IBC) to identify BICs for chosen MS responses. The framework is then demonstrated using all-dielectric MS cavities at optical telecommunication frequencies, including cylindrical, toroidal, and spherical configurations with Q-factors approaching $10^6$. Further examples include a cavity exhibiting extreme field localization within a highly subwavelength central pillar and two cavities of arbitrary shape.

This work provides a simple and general route to designing structures supporting high-\textit{Q} resonances with tailored field distributions, effectively \textit{synthesizing} these states in open cavities and offering a practical tool for a broad range of applications, including resonant devices, sensing, lasing, light-matter interactions, nanoantennas, optoelectronics, 6G technologies and beyond.

The time-harmonic $\exp{(\mathrm{j}\omega t)}$ convention, where $\omega$ denotes the angular frequency and $t$ the time, is assumed and suppressed.

\section{Direct Synthesis of Cavities Supporting Prescribed Resonances}\label{sec2}

\begin{figure}[ht]
\centering
\includegraphics[trim=55pt 55pt 55pt 55pt]{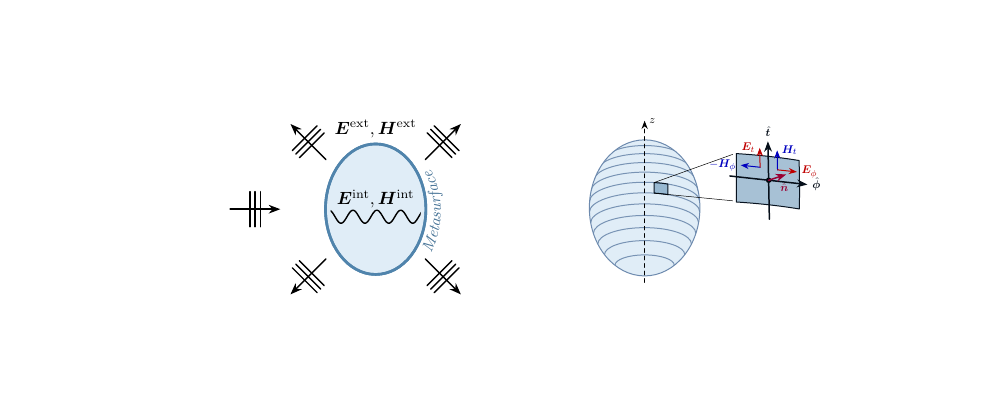}
\caption{MS cavity configuration. \textbf{Left}: MS cavity with internal and external fields. \textbf{Right}: Rotationally symmetric MS cavity with a local coordinate system tangent to the surface and two linear field polarizations defined in that local frame.}
\label{fig:configurations}
\end{figure}

We investigate cavities formed by MSs characterized by both electric and magnetic responses. As shown on the left of Fig.~\ref{fig:configurations}, the boundary-value problem is modeled in terms of total internal electric and magnetic fields, represented as standing waves denoted by $\bm{E}^{\mathrm{int}}$ and $\bm{H}^{\mathrm{int}}$, and total external fields, denoted by $\bm{E}^{\mathrm{ext}}$ and $\bm{H}^{\mathrm{ext}}$, which account for an incident excitation and the scattered fields. Under the assumption of the absence of magneto-electric effects, the boundary conditions governing the problem are given by \cite{doi:10.1098/rsta.2014.0362, PhysRevApplied.2.044011, brugnolo2025, Brugnolo_laserBICs}:
\begin{align}
    \label{eq:BoundaryConditions}
    \begin{split}
       \bm{Y}_\mathrm{m} \cdot \left(\hat{\bm{n}}\times \left(\bm{E}^{\mathrm{ext}}-\bm{E}^{\mathrm{int}}\right)\right) = -\frac{1}{2} \left(\bm{H}^{\mathrm{int}}_\mathrm{tan}+\bm{H}^{\mathrm{ext}}_\mathrm{tan}\right), \\
        \bm{Z}_\mathrm{e} \cdot \left(\hat{\bm{n}}\times \left(\bm{H}^{\mathrm{ext}}-\bm{H}^{\mathrm{int}}\right)\right) = \frac{1}{2}\left(\bm{E}^{\mathrm{int}}_\mathrm{tan}+\bm{E}^{\mathrm{ext}}_\mathrm{tan}\right),
    \end{split}
\end{align}
where $\hat{\bm{n}}$ denotes the unit normal vector to the surface pointing from the internal to the external region, as depicted on the right of Fig.~\ref{fig:configurations},  the subscript “tan” refers to the components of the field tangential to the surface, and  $\bm{Z}_\mathrm{e}$ ($\bm{Y}_\mathrm{m}$) represents the electric (magnetic) surface impedance (admittance) dyadic.

We propose an explicit synthesis method to derive the surface dyadics required to support a desired resonating standing wave within a cavity of chosen geometry, as highlighted by (i) in step (2) of Fig.~\ref{fig:workflow_block_scheme}. Given that the fields ($\bm{H}^{\mathrm{int}}$, $\bm{E}^{\mathrm{int}}$) are standing waves, it is possible to derive from \eqref{eq:BoundaryConditions} the local reactive response required to sustain them as cavity resonances. Rotational symmetry is adopted because it provides, at each surface point, a natural pair of orthogonal local axes allowing the problem to be separated into two independent polarization components, as illustrated on the right of Fig.~\ref{fig:configurations}. 
  
After the cavity geometry is defined, as illustrated in step (2) of Fig.~\ref{fig:workflow_block_scheme}, one has to ensure decoupling of the internal and external fields, suppressing radiation losses and forming a closed cavity. Assuming no cross-polarization effects and considering the local tangent space over which (\ref{eq:BoundaryConditions}) is applied lying on the $\phi t$-plane (see the right of Fig.~\ref{fig:configurations}), we have that $\bm{Z}_\mathrm{e} = Z_\mathrm{e}^{\phi\phi}\hat{\bm{\phi}}\hat{\bm{\phi}} + Z_\mathrm{e}^{tt}\hat{\bm{t}}\hat{\bm{t}}$ and  $\bm{Y}_\mathrm{m} = Y_\mathrm{m}^{\phi\phi}\hat{\bm{\phi}}\hat{\bm{\phi}} + Y_\mathrm{m}^{tt}\hat{\bm{t}}\hat{\bm{t}}$.  It can be shown from \eqref{eq:BoundaryConditions} that the cavity is closed when $Z_\mathrm{e}^{\phi\phi}Y_\mathrm{m}^{tt}=Z_\mathrm{e}^{tt}Y_\mathrm{m}^{\phi\phi}=1/4$ (see Supplementary material \cite{BrugnoloOnlineMethods2026}). By defining the total internal electric (magnetic) field evaluated at the boundary as $\bm{E}^{\mathrm{int}}_\mathrm{tan} = E^{\mathrm{int}}_\phi\hat{\bm{\phi}} + E^{\mathrm{int}}_t\hat{\bm{t}}$ ($\bm{H}^{\mathrm{int}}_\mathrm{tan} = H^{\mathrm{int}}_\phi\hat{\bm{\phi}} + H^{\mathrm{int}}_t\hat{\bm{t}}$), it follows that a resonating standing wave fully confined within the cavity is sustained by a MS that exhibits locally (see Supplementary material \cite{BrugnoloOnlineMethods2026}):
\begin{align}
    \label{eq:Local_RES_MS_Conditions}
    \begin{split}
        \bm{Z}_\mathrm{e} = \frac{E^{\mathrm{int}}_\phi}{2H^{\mathrm{int}}_t}\hat{\bm{\phi}}\hat{\bm{\phi}} - \frac{E^{\mathrm{int}}_t}{2H^{\mathrm{int}}_\phi}\hat{\bm{t}}\hat{\bm{t}}, \\
       \bm{Y}_\mathrm{m}=-\frac{H^{\mathrm{int}}_\phi}{2E^{\mathrm{int}}_t}\hat{\bm{\phi}}\hat{\bm{\phi}} +\frac{H^{\mathrm{int}}_t}{2E^{\mathrm{int}}_\phi}\hat{\bm{t}}\hat{\bm{t}}.
    \end{split}
\end{align}
Importantly, since the electric and magnetic fields of a standing wave in the time-harmonic domain are phase-shifted by $\pi/2$ rad \cite{staelin2011electromagnetics}, their ratios are purely imaginary. Thus, \eqref{eq:Local_RES_MS_Conditions} describes a purely reactive MS response. In general, the surface response is inhomogeneous and anisotropic. However, if the field ratios remain constant over the entire MS, the response becomes homogeneous. Furthermore, if linearly polarized fields aligned with the $\phi$- and $t$-axes, or vice versa, are assumed at all surface points, \eqref{eq:Local_RES_MS_Conditions} reduces to scalar impedance and admittance conditions.

\begin{figure}[ht]
\centering
\includegraphics[trim=55pt 55pt 55pt 55pt]{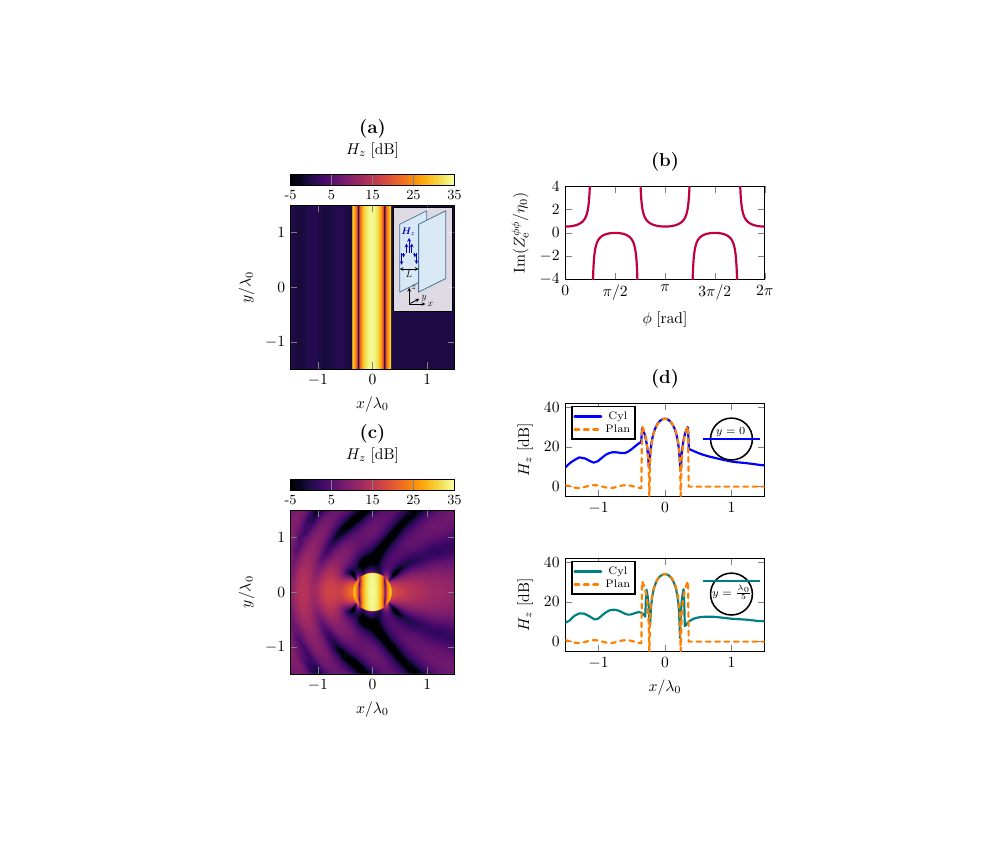}
\caption{(\textbf{a}): Normalized magnetic field dB magnitude for a planar MS cavity of thickness $L=0.7\lambda_0$ sustaining a quasi-BIC under TE$^z$ incidence. The inset depicts the cavity configuration. (\textbf{b}): Imaginary part of the normalized electric surface impedance, given by \eqref{eq:CylMScavity_Ze_Slablike_BIC}, necessary to sustain a planar cavity-like field distribution in a cylindrical cavity of radius $r_\mathrm{c} = 0.35\lambda_0$. Note that the magnetic surface admittance is given by $Y_\mathrm{m}=1/(4Z_\mathrm{e})$. To enable coupling to the quasi-BICs, a slight detuning of the MS was introduced in both cavities. (\textbf{c}): Numerical dB magnitude of the magnetic field for a cylindrical MS cavity with $r_\mathrm{c} = 0.35\lambda_0$ formed by an inhomogeneous MS, whose electric surface impedance is shown in \textbf{(b)}, sustaining a quasi-BIC with planar cavity-like field distribution under TE$^z$ incidence. (\textbf{d}): Normalized magnetic field dB magnitude for the cylindrical MS cavity along the $y=0$ cut (top) and $y=0.2\lambda_0$ cut (bottom), compared with the $y$-independent planar cavity field.}
\label{fig:fig1}
\end{figure}

To illustrate the effectiveness of \eqref{eq:Local_RES_MS_Conditions} in the design of MS cavities—where both the geometry and field distribution can be chosen by the designer—we show how the response of a cylindrical MS cavity can be synthesized to support a resonating standing wave derived from a planar MS cavity. We consider the Cartesian coordinate system  $(x, y, z)$ and a TE$^z$ polarized field in an empty planar MS cavity infinitely extended on the $yz$-plane and varying along $x$, as shown in the inset of Fig.~\ref{fig:fig1}(a). The planar MS cavity occupies the region $-L/2  \leq x \leq L/2$. The internal fields are written as \cite{staelin2011electromagnetics, Brugnolo_laserBICs}
\begin{equation}
    \label{eq:slab_intenral_fields}
      \bm{H}^{\mathrm{s, int}}=\mathrm{j}H_0\cos(k_0x)\hat{\bm z}, \hspace{0.5cm} \bm{E}^{\mathrm{s, int}}=\eta_0 H_0\sin(k_0x)\hat{\bm y},
\end{equation}
where $k_0=2\pi/\lambda_0$ ($\eta_0=\sqrt{\mu_0/\varepsilon_0}$) is the free-space wavenumber (impedance), with $\lambda_0$ denoting the free-space wavelength and $\mu_0$ and $\varepsilon_0$ the free-space permeability and permittivity, respectively. We now wish to use these fields to synthesize a cylindrical MS forming a cavity that supports a resonance with similar field distribution. Considering the cylindrical coordinate system $(\rho,\phi,z)$ and a cylindrical MS cavity of radius $r_\mathrm{c}$, centered at the origin and infinitely extended along $z$, the tangential field components can be obtained from \eqref{eq:slab_intenral_fields}. First, the fields must be evaluated at $x = r_\mathrm{c}\cos(\phi)$. Second, while the magnetic field remains the same, we need to project the electric field onto the cylindrical surface extracting its $\phi$-component. This results in $\bm{E}^{\mathrm{int}}_{\phi}=\eta_0 H_0\cos(\phi)\sin(k_0r_\mathrm{c}\cos(\phi))\hat{\bm \phi}$. Applying \eqref{eq:Local_RES_MS_Conditions}, we conclude that the conditions necessary to sustain a planar cavity-like resonance in a cylindrical MS cavity can be written as functions of $r_\mathrm{c}$ and $\phi$ as:
\begin{equation}
\label{eq:CylMScavity_Ze_Slablike_BIC}
       Z^{\phi\phi}_\mathrm{e}  = -\frac{\mathrm{j}\eta_0}{2}\cos(\phi)\tan\left(k_0r_\mathrm{c}\cos(\phi)\right),
\end{equation}
and $Y^{zz}_\mathrm{m}=1/(4Z_\mathrm{e})$. Note that, in the present configuration, $\hat{\bm{z}}  = \hat{\bm{t}}$.

Fig.~\ref{fig:fig1}(a) shows a quasi-BIC excited in a planar MS cavity of thickness $L = 0.7\lambda_0$ by an incident plane wave propagating along $x$. The normalized magnetic field dB magnitude, defined as $H_z[\mathrm{dB}]=20\log_{10}| H_z/H_\mathrm{ref}|$, where $H_\mathrm{ref}$ is the reference magnetic-field amplitude associated with the excitation, is reported in the $xy$-plane. Analogous definitions are used throughout the paper for other field components and polarizations. The quasi-BIC exhibits its characteristic standing-wave pattern within the cavity.  For a cylindrical MS cavity with radius $r_\mathrm{c}=0.35\lambda_0$, the local $\phi$-dependent response is calculated from \eqref{eq:CylMScavity_Ze_Slablike_BIC}. The resulting normalized surface impedance, $\mathrm{Im}(Z^{\phi\phi}_\mathrm{e}/\eta_0)$, is shown in Fig.~\ref{fig:fig1}(b). The MS locally becomes a perfect electric conductor (PEC) when $\mathrm{Im}(Z_\mathrm{e}/\eta_0) \rightarrow 0$ and a perfect magnetic conductor (PMC) when $\mathrm{Im}(Z_\mathrm{e}/\eta_0) \rightarrow \pm\infty$. Applying this response, we numerically simulated in COMSOL Multiphysics the cylindrical cavity under the same plane wave incidence as for the planar MS cavity. Results are reported in Fig.~\ref{fig:fig1}(c-d). Fig.~\ref{fig:fig1}(c) shows the normalized magnetic field dB magnitude on the $xy$-plane. Fig.~\ref{fig:fig1}(d) compares the magnitudes of the internal magnetic fields of the $y$-independent planar MS cavity with two selected $y$-cuts of the cylindrical cavity, namely $y=0$ (top) and $y=0.2\lambda_0$ (bottom). The field profiles overlap inside the cylindrical cavity, demonstrating that a quasi-BIC with the desired planar cavity-like field distribution was excited. This capability enables resonances typically associated with one geometry to be realized in cavities of a completely different shape—for example, rectangular-waveguide-like modes in a circular geometry—opening new possibilities for unconventional cavity and waveguide design.

\section{Inverse Synthesis from Homogeneous and Isotropic Boundary Responses}\label{sec3}
In practice, realizing MSs with precisely controlled inhomogeneous responses poses a significant challenge. Conversely, homogeneous responses can be achieved using established models \cite{SurfaceParticlesMonti, JacobsenDirectionalScattering, brugnolo2025, Brugnolo_laserBICs}. This corresponds to cases in which the field ratios in \eqref{eq:Local_RES_MS_Conditions} remain constant over the entire MS. Such cases are of practical interest, for example, when fabrication techniques provide MSs with specific responses that can be directly integrated into suitable cavity designs. So far, the MS synthesis problem has been modeled by decoupling the external and internal fields, synthesizing the MS response from the internal fields (see (i) in step (2) of Fig.~\ref{fig:workflow_block_scheme}), and then reintroducing a weak coupling allowing the internal resonance to be externally excited. In this section, aiming to equip the designer with an additional, simple and effective tool to address the problem at hand, we introduce an inverse synthesis method to identify cavity resonances associated with chosen MS responses, as indicated by (ii) in step (2) of Fig.~\ref{fig:workflow_block_scheme}.

Under the assumptions of cavity closure and a homogeneous, isotropic response, and considering only the cavity interior, \eqref{eq:BoundaryConditions} reduces to the IBC:
\begin{equation}
    \label{eq:IBC_oneside}
       -Z_\mathrm{s}\hat{\bm{n}}\times \bm{H}^{\mathrm{int}} = \bm{E}^{\mathrm{int}}_\mathrm{tan},
\end{equation}
where $Z_\mathrm{s}=2Z_\mathrm{e}$. Equation \eqref{eq:IBC_oneside} is readily available, for instance, in COMSOL Multiphysics. Hence, employing an eigenfrequency solver with IBCs identifies resonances in closed cavities for selected MS responses, expressed through $Z_\mathrm{s}$. These responses can then be realized using physical models, enabling the resonances to be excited as quasi-BICs.

\begin{figure}
\centering
\includegraphics[trim=55pt 55pt 55pt 55pt]{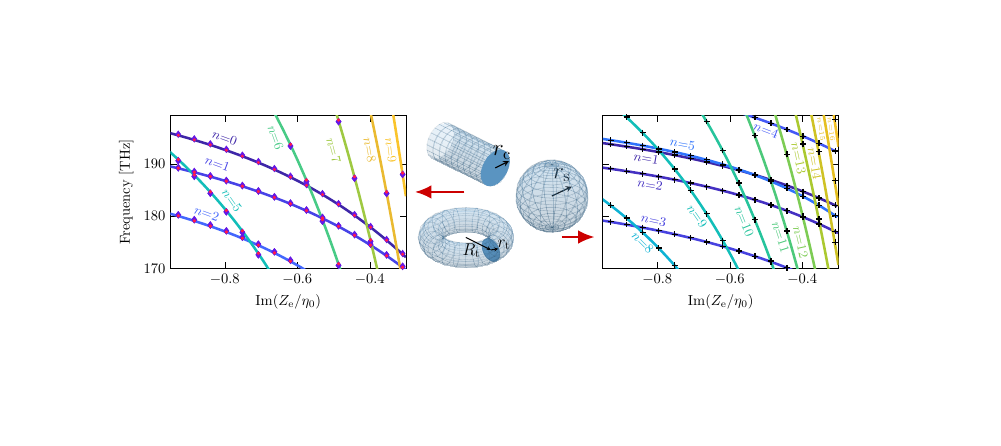}
\caption{Resonant frequencies of cylindrical, toroidal, and spherical MS cavities as a function of the imaginary part of the normalized electric surface impedance. The magnetic surface admittance is given by $Y_\mathrm{m}=1/(4Z_\mathrm{e})$. \textbf{Left}: Curves represent the analytical solutions for cylindrical MS cavities of $r_\mathrm{c} = 0.788\lambda_0$. Numerical solutions for cylindrical and toroidal cavities are marked by
    \cylmarker\ and \tormarker, respectively. The simulated toroidal cavities have major radius  $R_\mathrm{t} = 3\lambda_0$ and minor radius $r_\mathrm{t} = 0.788\lambda_0$.  \textbf{Center}: Geometries of the cylindrical, toroidal, and spherical MS cavities. \textbf{Right}: Curves represent the analytical solutions for spherical MS cavities of $r_\mathrm{s} = 1.4\lambda_0$. Ticks mark the numerical solutions.}
    \label{fig:resonances_vs_ImZe}
\end{figure}

As a demonstration, we start by analyzing MS cavities with cylindrical, toroidal, and spherical geometries. An additional analysis of non-canonical and non-symmetric geometries is provided at the end of section \ref{sec4}. The resonant modes were determined using the eigenfrequency solver in COMSOL Multiphysics with IBCs, sweeping $Z_\mathrm{s}$. The radius of the cylindrical cavity, as well as the minor radius of the toroidal cavity, is $r_\mathrm{c}=r_\mathrm{t}= 0.788\lambda_0$, whereas the major radius of the toroidal cavity is $R_\mathrm{t}= 3\lambda_0$. The spherical cavity has radius $r_\mathrm{s}=1.4 \lambda_0$ (see Fig.~\ref{fig:resonances_vs_ImZe}). The toroidal solutions are calculated for azimuthal index $m=0$. The eigenfrequencies are reported as functions of $\mathrm{Im}(Z_\mathrm{e}/\eta_0)$ in Fig.~\ref{fig:resonances_vs_ImZe}. In the left panel, numerical solutions for cylindrical and toroidal cavities are marked by
\cylmarker\ and \tormarker, respectively.  In the right panel, ticks mark numerical solutions for the spherical MS cavity.  Analytical solutions for empty cylindrical and spherical cavities take the following forms \cite{brugnolo2025, Brugnolo_laserBICs}:
\begin{align}
    \label{eq:Analytical_BIC_solutions}
    \begin{split}
       2F_n\left(k_0r\right)\frac{Z_\mathrm{e}}{\eta_0} - \mathrm{j}F'_n\left(k_0r\right) = 0, \\
       2F'_n\left(k_0r\right)\frac{Z_\mathrm{e}}{\eta_0} + \mathrm{j}F_n\left(k_0r\right) = 0.
    \end{split}
\end{align}
Here, $F_n(\cdot)$ denotes either the Bessel function of the first kind or the Riccati-Bessel function of the first kind of order $n$, depending on whether cylindrical or spherical geometry is considered. The prime $'$ indicates differentiation with respect to the entire argument and $r = r_\mathrm{c}$, $r_\mathrm{s}$ for cylindrical and spherical cavities, respectively. The two equations are needed to describe both TE and TM polarizations in the underlying analytical problems. As shown in Fig.~\ref{fig:resonances_vs_ImZe}, the curves given by \eqref{eq:Analytical_BIC_solutions} match the numerical results, allowing an immediate identification of the mode order $n$. Toroidal solutions are also well described by the cylindrical analytical solutions. 

We conclude that IBCs are well suited for modeling the internal problem and can be readily used to identify the cavity resonances. The resonances of interest must then be selected by assessing their compatibility with external modes that can be used for their excitation. Once this is established, using the relation $Z_\mathrm{s}=2Z_\mathrm{e}$, the problem can be recast as a two-sided one in which both internal and external fields are considered. This formulation enables the implementation of a physical design targeting the response defined by $Z_\mathrm{e}$ and $Y_\mathrm{m}=1/(4Z_\mathrm{e})$. 

\section{All-Dielectric Designs for Photonic Applications}\label{sec4}
Once the boundary-condition synthesis problem has been solved, that is, once the targeted internal resonance, $(\bm{E}^{\mathrm{int}},\bm{H}^{\mathrm{int}})$, and the corresponding MS response, expressed in terms of $(\bm{Z}_\mathrm{e}, \bm{Y}_\mathrm{m})$, have been determined, it becomes necessary to implement a suitable physical design, as illustrated in step (3) of Fig.~\ref{fig:workflow_block_scheme}. MSs can be treated as homogenized impedance sheets, and all-dielectric schemes incorporating both electric and magnetic dipole contributions have been shown to be suitable for implementing cavities that support quasi-BICs \cite{brugnolo2025, BrugnoloEuCAP2025, Brugnolo_laserBICs}.

In this section, we present silicon-based MS cavity designs operating at optical telecommunication frequencies, namely $193.4$ THz, corresponding to $\lambda_0=1.55~\mu\mathrm{m}$ and a relative permittivity of $\varepsilon_\mathrm{r}=12.08$. Q-factors are calculated as $Q = \mathrm{Re}(f)/(2\mathrm{Im}(f))$ \cite{https://doi.org/10.1002/lpor.201700113}, where $f$ is the complex frequency obtained from the eigenfrequency solver. The quasi-BICs in the various configurations were excited by TE$^z$-polarized plane waves propagating along $x$, except for the toroidal MS cavity, where the quasi-BIC was excited by a TM$_{01}$ circular-waveguide mode propagating along $z$. A detailed explanation of the MS and cavity design procedures (see step (3) of Fig.~\ref{fig:workflow_block_scheme}) is provided in the Supplementary material \cite{BrugnoloOnlineMethods2026}.

\begin{figure}[t]
\centering
\includegraphics[trim=55pt 55pt 55pt 55pt]{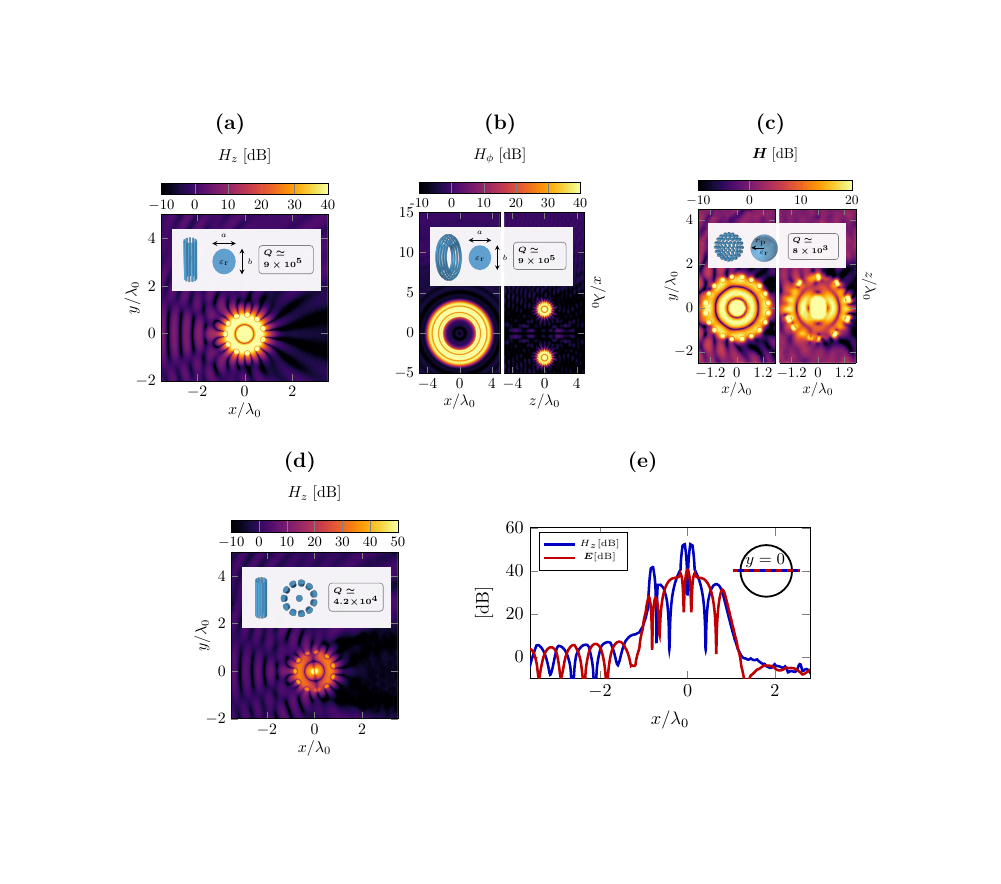}
\caption{%
    Simulated field distributions (dB) in silicon
    ($\varepsilon_\mathrm{r}=12.08$) MS cavities. Insets show the corresponding
    cavity geometries and simulated Q-factors.
    \textbf{(a)} Cylindrical configuration on the $xy$-plane, with
    $r_\mathrm{c}=0.788\lambda_0$, lattice constant $d=0.45\lambda_0$,
    and elliptical pillars with minor and major diameters
    $a=0.2328\lambda_0$ and $b=0.2712\lambda_0$.
    \textbf{(b)} Toroidal configuration on the $xy$- and $zx$-planes,
    with $r_\mathrm{t}=0.788\lambda_0$ and $R_\mathrm{t}=3\lambda_0$,
    formed by tori with the same $d$, $a$, and $b$ as in (a).
    \textbf{(c)} Spherical configuration on the $xy$- and $xz$-planes,
    with $r_\mathrm{s}=1.4\lambda_0$ and particle radius
    $r_\mathrm{p}=0.1542\lambda_0$.
    \textbf{(d)} Cylindrical configuration with extreme focusing on a
    central pillar of radius $r_\delta=0.15\lambda_0$; the cavity radius
    and lattice constant are as in (a), while the MS pillar diameters are
    $a=0.216\lambda_0$ and $b=0.3456\lambda_0$.
    \textbf{(e)} Magnetic- and electric-field magnitude profiles along
    the $y=0$ cut of the configuration in (d).
    }
    \label{fig:qBICs_configs}
\end{figure}

First, three empty MS cavities of cylindrical, toroidal, and spherical geometries were simulated, demonstrating the excitation of the selected quasi-BICs and the resulting strong field localization. For all geometries, the  MSs exhibited an approximate response of $Z_\mathrm{e}/\eta_0 = -\mathrm{j}0.83$ and $Y_\mathrm{m}\eta_0 = \mathrm{j}0.3$. Based on this response, the resonances of interest were identified as the $n=0$ mode for the cylindrical cavity, the $n=0$, $m=0$ mode for the toroidal cavity, and the $n=1$ mode for the spherical cavity, as can be inferred by the curves in Fig.~\ref{fig:resonances_vs_ImZe}. As shown in the inset of Fig.~\ref{fig:qBICs_configs}(a), the empty cylindrical MS cavity was realized using 11 equally spaced cylindrical pillars with elliptical cross sections. The empty toroidal MS cavity was similarly formed by 11 equally spaced tori with elliptical cross sections (Fig.~\ref{fig:qBICs_configs}(b)). Both configurations support high-$Q$ quasi-BICs, with Q-factors of approximately $9 \times 10^5$. In the toroidal cavity, the azimuthally invariant $m=0$ mode distributes the enhanced field around the torus while retaining a Q-factor comparable to that of the cylindrical cavity. This shows that high-$Q$ field enhancement need not be restricted to an isolated hotspot. The spherical MS cavity was implemented using the model reported in \cite{SurfaceParticlesMonti}. In this case, the MS is formed by spherical particles distributed over a spherical surface according to a ring-based geodesic tiling algorithm (see Supplementary material \cite{BrugnoloOnlineMethods2026}), as shown in Fig.~\ref{fig:qBICs_configs}(c). The resulting quasi-BIC exhibits a Q-factor of approximately $8 \times 10^3$. Fig.~\ref{fig:qBICs_configs}(a-c) shows the normalized magnetic-field dB magnitude on selected planes for the three cavities, highlighting the strong field enhancement achieved in all cases. The same target electric and magnetic surface responses support distinct mode families across the three geometries, indicating how a common boundary-confinement condition can accommodate different internal standing-wave patterns and geometries.

Second, using a cylindrical MS cavity containing a highly sub-wavelength silicon pillar at the center, we show that MS cavities can further concentrate extreme fields within internal elements, demonstrating that the approach extends to inhomogeneous cavities. Maxima of both electric and magnetic fields are localized within the pillar, which occupies only $3.6\%$ of the cavity cross-sectional area, while the quasi-BIC retains a Q-factor of approximately $4.2\times10^4$ (Fig.~\ref{fig:qBICs_configs}(d,e)). This demonstrates that our approach allows for targeted field localization within a small material region while maintaining a high Q-factor, providing a route to enhanced light-matter interactions within internal inclusions. Importantly, both the synthesis of boundary conditions for chosen resonances and the identification of resonances for a given MS response remain applicable in the presence of internal objects. The framework therefore enables these objects to be incorporated directly into the cavity design as targeted regions of field localization.

\begin{figure}[h]
\centering
\includegraphics[trim=55pt 55pt 55pt 55pt]{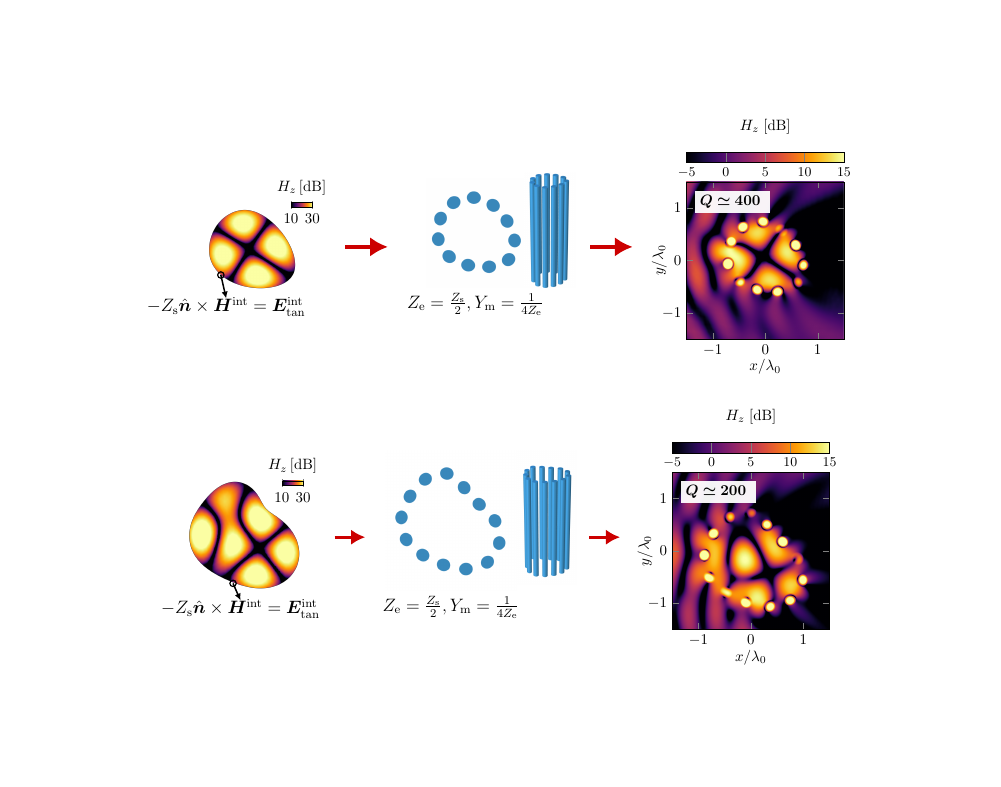}
\caption{Realization of two arbitrarily shaped, empty MS cavities with chosen responses supporting quasi-BICs. The eigenfields are obtained using \eqref{eq:IBC_oneside}, where $Z_\mathrm{s}$ encodes the desired MS response. After selecting the eigenfield of interest, the physical MS is implemented and simulated under illumination by a linearly polarized TE$^z$ plane wave propagating along $x$, yielding quasi-BICs with Q-factors of approximately 400 and 200.}
    
    \label{fig:Blob_MS_cavities}
\end{figure}

Third, we present two designs for non-canonical and non-symmetric cavities, demonstrating the generality of the proposed method. As shown in Fig.~\ref{fig:Blob_MS_cavities}, the desired eigenmodes of two arbitrarily shaped cavities were identified using \eqref{eq:IBC_oneside}. The cavities were then implemented using the same silicon-pillar MS as the empty cylindrical cavity. Following fine-tuning of the MS, the two configurations exhibited quasi-BICs with Q-factors of approximately 400 and 200, respectively. Despite substantial variations in Q-factor, the realized quasi-BICs retain the principal spatial features of the selected impedance-boundary eigenmodes, demonstrating that the targeted modal structure persists in discrete dielectric MS implementations beyond canonical cavity geometries.

\section{Discussion}
We have developed a unified framework for synthesizing highly resonant open cavities through boundary engineering rather than volumetric structuring. Combining boundary-condition synthesis, one-sided impedance-boundary eigenmode analysis and full-wave implementation, the approach supports two complementary routes: synthesizing the surface response for a chosen internal standing wave, or identifying resonances compatible with a given homogeneous and isotropic MS response. Together, these routes establish a systematic connection between desired modal properties and the boundary responses required to realize them.

We first showed that electric and magnetic surface responses can be synthesized to sustain chosen standing-wave distributions through a direct synthesis method. A cylindrical cavity formed by an inhomogeneous MS supported a planar cavity-like quasi-BIC, demonstrating that field patterns associated with one geometry can be realized in another. This expands modal design freedom within a chosen cavity shape, opening possibilities for unconventional cavity and waveguide designs.

For homogeneous and isotropic MS responses, the IBC-based inverse synthesis method showed excellent agreement with the analytical solutions when applied to canonical geometries. This provides a practical route to resonance identification without geometry-specific analytical derivations, allowing cavity design to begin from an available MS response.

Finally, full-wave simulations demonstrated silicon-based MS designs at telecommunication frequencies, with cylindrical and toroidal cavities exhibiting Q-factors approaching $10^6$. Spherical and non-canonical designs further demonstrated geometrical versatility. A cylindrical cavity containing a highly subwavelength silicon pillar localized both electric- and magnetic-field maxima within the inclusion while retaining $Q\simeq4.2\times10^4$. This result shows that internal objects can be incorporated directly into the design as targeted regions of field enhancement, providing a route to extreme light-matter interactions.

Overall, the framework connects prescribed modal properties and available MS responses to externally excitable quasi-BICs. The ability to engineer both the supported modes and their field localization provides a foundation for a new class of resonators  with potential applications in sensing, lasing, nonlinear optics, nanoantennas, near-infrared telecommunications, integrated photonic devices, and beyond. \\ \\

\bmhead{Author contributions}
P.B. conceived the study, developed the methodology and design, performed the analysis and simulations, prepared the figures, and wrote the original manuscript. R.E.J. contributed to the methodology, design, analysis, and interpretation of the results, and reviewed and edited the manuscript. S.A. contributed to the analysis and interpretation of the results and reviewed the manuscript. M.G. supervised the project, contributed to the conceptualization, methodology, and interpretation of the results, and reviewed and edited the manuscript. All authors approved the final manuscript.

\bmhead{Competing interests}
The authors declare no competing interests.

\bmhead{Funding}
This work was supported by the Swedish Research Council (Vetenskapsrådet) through the SEE-6GIA consortium (Sustainable and Energy Efficient 6G Integrated Antennas).

\bmhead{Ethics}
Ethics approval was not required for this study.

\bmhead{Acknowledgments}
The authors have no acknowledgments to declare.

\bmhead{Data availability}
The data supporting the findings of this study are available within the article.

\end{document}

\title{\Large\textbf{General Boundary-Engineering Framework for the
Synthesis of Resonant Open Cavities -- Supplementary Material }}

\author{
Pietro Brugnolo$^{1}$,
Rasmus E. Jacobsen$^{2}$,
Samel Arslanagi\'c$^{2}$,
Mats Gustafsson$^{1}$\\[1.4em]
$^{1}$\textit{Department of Electrical and Information Technology, Lund University,}\\
\textit{Ole R\"omers v\"ag 3, 223 63 Lund, Sweden}\\[0.3em]
$^{2}$\textit{Department of Space Research and Space Technology,}\\
\textit{Technical University of Denmark, DK-2800 Lyngby, Denmark}
}

\date{}

\maketitle
\newpage
\large
\newpage

\section{Closure Condition and Response Synthesis}
\label{sec:App_Closure_cond}
The second step of the proposed framework (see step (2) of Fig.1 in the manuscript) requires decoupling internal and external fields and solving the problem considering only the internal fields. This means that the boundary condition (1) in the manuscript can be reduced to:
\begin{align}
   2\bm{Y}_\mathrm{m} \cdot \left(\hat{\bm{n}}\times \bm{E}^{\mathrm{int}}_{\mathrm{tan}}\right)
   &= \bm{H}^{\mathrm{int}}_{\mathrm{tan}},
   \label{eq:BoundaryConditions_compact_appendix_Ym} \\
   -2\bm{Z}_\mathrm{e} \cdot \left(\hat{\bm{n}}\times \bm{H}^{\mathrm{int}}_{\mathrm{tan}} \right)
   &= \bm{E}^{\mathrm{int}}_{\mathrm{tan}}.
   \label{eq:BoundaryConditions_compact_appendix_Ze}
\end{align}
By introducing  $\widetilde{\bm{Z}}_\mathrm{e}= \hat{\bm{n}}\times \bm{Z}_\mathrm{e} \times \hat{\bm{n}}$, \eqref{eq:BoundaryConditions_compact_appendix_Ze} becomes: 
\begin{equation}
    2  \hat{\bm{n}}\times \widetilde{\bm{Z}}_\mathrm{e} \cdot\bm{H}^{\mathrm{int}}_{\mathrm{tan}} 
   = \bm{E}^{\mathrm{int}}_{\mathrm{tan}},
   \label{eq:BoundaryConditions_compact_appendix_Ze_1}
\end{equation}
and, substituting \eqref{eq:BoundaryConditions_compact_appendix_Ze_1} into \eqref{eq:BoundaryConditions_compact_appendix_Ym}, we get:
\begin{equation}
    4\bm{Y}_\mathrm{m} \cdot \left(\hat{\bm{n}}\times \left( \hat{\bm{n}}\times \widetilde{\bm{Z}}_\mathrm{e} \cdot\bm{H}^{\mathrm{int}}_{\mathrm{tan}}\right)\right)
   = \bm{H}^{\mathrm{int}}_{\mathrm{tan}},
   \label{eq:BoundaryConditions_compact_appendix_Ym_Ze}
\end{equation}
which, using the identity $\hat{\bm n}\times\left(\hat{\bm n}\times \widetilde{\bm{Z}}_\mathrm{e} \cdot\bm{H}^{\mathrm{int}}_{\mathrm{tan}}\right)=-\widetilde{\bm{Z}}_\mathrm{e} \cdot\bm{H}^{\mathrm{int}}_{\mathrm{tan}}$ reduces to:
\begin{equation}
    -4\bm{Y}_\mathrm{m} \cdot  \widetilde{\bm{Z}}_\mathrm{e} \cdot\bm{H}^{\mathrm{int}}_{\mathrm{tan}}
   = \bm{H}^{\mathrm{int}}_{\mathrm{tan}}.
   \label{eq:BoundaryConditions_compact_appendix_Ym_Ze_1}
\end{equation}
Substituting back $\bm{Z}_\mathrm{e}$ we conclude that the following identity is associated with a closed MS cavity: 
\begin{equation}
    -\bm{Y}_\mathrm{m} \cdot  \left(\hat{\bm{n}}\times \bm{Z}_\mathrm{e} \times \hat{\bm{n}}\right)
   = \frac{1}{4} \bm{I}_\mathrm{tan},
   \label{eq:BoundaryConditions_compact_appendix_Ym_Ze_2}
\end{equation}
where $\bm{I}_\mathrm{tan}$ is the identity dyadic on the tangential plane.  Considering rotationally symmetric cavities  with local tangent space on the $\phi t$-plane, as shown on the right of Fig. 2 in the manuscript, and diagonal dyadics  $\bm{Z}_\mathrm{e} = Z_\mathrm{e}^{\phi\phi}\hat{\bm{\phi}}\hat{\bm{\phi}} + Z_\mathrm{e}^{tt}\hat{\bm{t}}\hat{\bm{t}}$ and  $\bm{Y}_\mathrm{m} = Y_\mathrm{m}^{\phi\phi}\hat{\bm{\phi}}\hat{\bm{\phi}} + Y_\mathrm{m}^{tt}\hat{\bm{t}}\hat{\bm{t}}$,  \eqref{eq:BoundaryConditions_compact_appendix_Ym_Ze_2} results in:

\begin{equation}
    Z_\mathrm{e}^{\phi\phi}Y_\mathrm{m}^{tt}=Z_\mathrm{e}^{tt}Y_\mathrm{m}^{\phi\phi}=\frac{1}{4}.
    \label{eq:ZY_025_rot_sym}
\end{equation}

The local MS response required to sustain the standing wave $\left(\bm{E}^{\mathrm{int}}, \bm{H}^{\mathrm{int}}\right)$ as a cavity resonance, as illustrated by (i) in step (2) of Fig.1 in the manuscript, is synthesized by defining the tangential electric and magnetic fields at the boundary as $\bm{E}^{\mathrm{int}}_\mathrm{tan} = E^{\mathrm{int}}_\phi\hat{\bm{\phi}} + E^{\mathrm{int}}_t\hat{\bm{t}}$ and $\bm{H}^{\mathrm{int}}_\mathrm{tan} = H^{\mathrm{int}}_\phi\hat{\bm{\phi}} + H^{\mathrm{int}}_t\hat{\bm{t}}$, respectively. The explicit expressions for the dyadics can be derived from Eqs.~\eqref{eq:BoundaryConditions_compact_appendix_Ym} and \eqref{eq:BoundaryConditions_compact_appendix_Ze} as:
\begin{align}
    \label{eq:App_Local_RES_MS_Conditions}
    \begin{split}
        \bm{Z}_\mathrm{e} = \frac{E^{\mathrm{int}}_\phi}{2H^{\mathrm{int}}_t}\hat{\bm{\phi}}\hat{\bm{\phi}} - \frac{E^{\mathrm{int}}_t}{2H^{\mathrm{int}}_\phi}\hat{\bm{t}}\hat{\bm{t}}, \\
       \bm{Y}_\mathrm{m}=-\frac{H^{\mathrm{int}}_\phi}{2E^{\mathrm{int}}_t}\hat{\bm{\phi}}\hat{\bm{\phi}} +\frac{H^{\mathrm{int}}_t}{2E^{\mathrm{int}}_\phi}\hat{\bm{t}}\hat{\bm{t}}.
    \end{split}
\end{align}
\newpage

\section{Metasurface Modeling}
\label{sec:App_MS_modelling}
\begin{figure}[ht]
    \centering
    \input{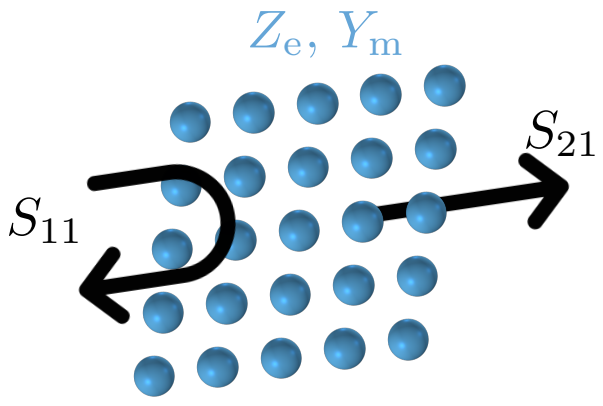}
    \caption{Particle model with reflection ($S_{11}$) and transmission ($S_{21}$) coefficients.}
    \label{fig:MS_S11_S21}
\end{figure}
As already introduced, MSs can be treated as homogenized impedance/admittance sheets. The effective MS response in terms of $Z_\mathrm{e}$ and $Y_\mathrm{m}$ can be derived by performing a full-wave simulation and using the following relation,
which links effective impedances to the S-parameters of the MS in planar configuration \cite{Akram_20, PhysRevLett.110.197401, 1580755}:
\begin{align}
    \label{eq:EffectiveImpedances_from_S_parameters}
    \begin{split}
       \frac{Z_\mathrm{e}}{\eta_0} &= \frac{(1+S_{21}+S_{11})}{2(1-S_{21}-S_{11})} , \\
       Y_\mathrm{m}\eta_0 &= \frac{(1+S_{21}-S_{11})}{2(1-S_{21}+S_{11})},
    \end{split}
\end{align}
where, as shown in Fig. S\ref{fig:MS_S11_S21},  $S_{21}$ is the transmission coefficient and $S_{11}$ is the reflection coefficient. Finding a desired response requires sweeping/optimizing the MS parameters.

Whenever analytical models describing the MS response are unavailable, the designer relies on \eqref{eq:EffectiveImpedances_from_S_parameters}. In the present work, this is the case for the pillar-/torus-based MSs used to implement cylindrical and toroidal MS cavities, where the diameters $a$ and $b$ were optimized through full-wave simulations.  However, the spherical-particle MS has an associated analytical model which can be used directly to optimize the design parameters \cite{SurfaceParticlesMonti}. The MS comprises a grid of spherical dielectric particles with radius $r_\mathrm{p}$ and lattice constant $d$, each with relative permittivity $\varepsilon_\mathrm{r,p}$, embedded in a host medium $\varepsilon_\mathrm{r,h}$, which in the present work is vacuum. For the present vacuum-host configuration and normal plane-wave incidence, the surface response is given by:
\begin{align}
    \label{eq:ZY_ParticlesModel_analytical}
    \begin{split}
       \frac{Z_\mathrm{e}}{\eta_0} &= -\mathrm{j}\left(\frac{d^2\mathrm{Re}\left(\alpha_\mathrm{e}^{-1}\right)}{k_0}+\frac{\sin(k_0R_0)}{4}-\frac{\cos(k_0R_0)}{4k_0R_0}\right), \\
       Y_\mathrm{m}\eta_0 &= -\mathrm{j}\left(\frac{d^2\mathrm{Re}\left(\alpha_\mathrm{m}^{-1}\right)}{k_0}+\frac{\sin(k_0R_0)}{4}-\frac{\cos(k_0R_0)}{4k_0R_0}\right),
    \end{split}
\end{align}
where $R_0 = d/1.438$, $\alpha_\mathrm{e} = \mathrm{j}6\pi A_1/k_0^3$, and $\alpha_\mathrm{m} =  \mathrm{j}6\pi B_1/k_0^3$ represent the dynamic polarizabilities of a particle. $A_1$ and $B_1$ are the dipolar Mie scattering coefficients:
\begin{align}
    \label{eq:DipolarMieCoeff}
    \begin{split}
       A_n &= \frac{n_\mathrm{p}\hat{J}_n(n_\mathrm{p} x_\mathrm{p})\hat{J}_n'(n_\mathrm{h} x_\mathrm{p}) - n_\mathrm{h}\hat{J}_n(n_\mathrm{h} x_\mathrm{p})\hat{J}_n'(n_\mathrm{p} x_\mathrm{p})}{n_\mathrm{p}\hat{J}_n(n_\mathrm{p} x_\mathrm{p})\hat{H}^{(2)'}_n(n_\mathrm{h} x_\mathrm{p}) - n_\mathrm{h}\hat{H}^{(2)}_n(n_\mathrm{h} x_\mathrm{p})\hat{J}_n'(n_\mathrm{p} x_\mathrm{p})}, \\
       B_n &= \frac{n_\mathrm{h}\hat{J}_n(n_\mathrm{p} x_\mathrm{p})\hat{J}_n'(n_\mathrm{h} x_\mathrm{p}) - n_\mathrm{p}\hat{J}_n(n_\mathrm{h}x_\mathrm{p})\hat{J}_n'(n_\mathrm{p} x_\mathrm{p})}{n_\mathrm{h}\hat{J}_n(n_\mathrm{p} x_\mathrm{p})\hat{H}^{(2)'}_n(n_\mathrm{h} x_\mathrm{p}) - n_\mathrm{p}\hat{H}^{(2)}_n(n_\mathrm{h} x_\mathrm{p})\hat{J}_n'(n_\mathrm{p} x_\mathrm{p})}.
    \end{split}
\end{align}
Here, $n_i=\sqrt{\varepsilon_{\mathrm{r},i}}$ (with $i=\mathrm{p,h}$), $x_\mathrm{p}= k_0 r_\mathrm{p}$, and   $\hat{J}_n(\cdot)$ and $\hat{H}^{(2)}_n(\cdot)$ denote Riccati-Bessel functions and Riccati-Hankel functions of the second kind \cite{Balanis2012AdvancedEM}, respectively. The prime $'$ denotes the derivative with respect to the entire argument.

\section{Cavity Modeling}
\begin{figure}[h]
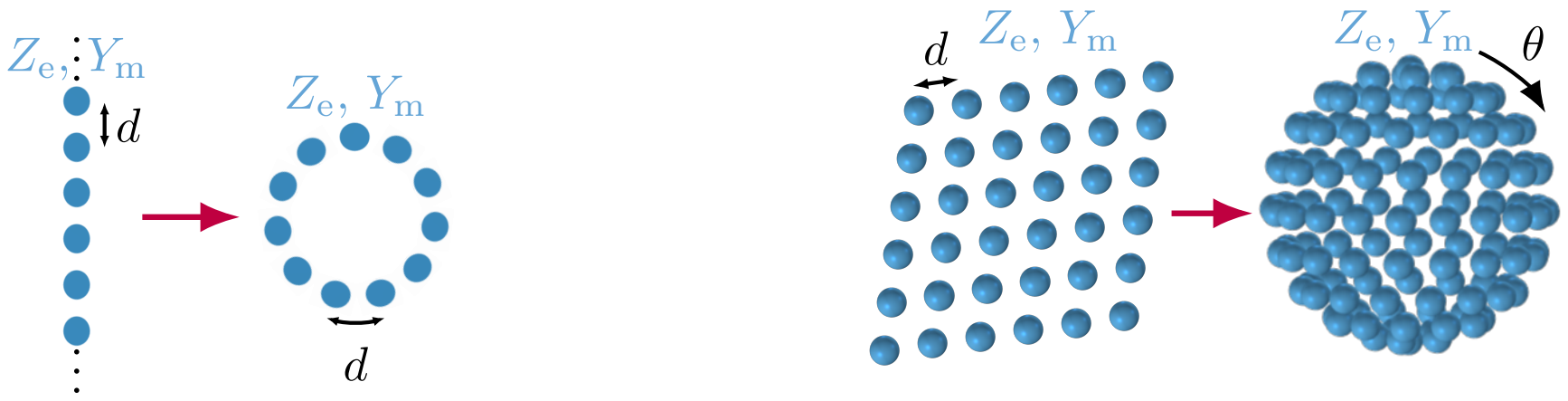

    \centering

    % ---- Left figure ----
    \begin{minipage}[c]{0.4\textwidth}
        \centering
        \input{supplement_figures/Cylindrical_cavity_modeling}
    \end{minipage}
    \hspace{1cm}
    % ---- Right figure ----
    \begin{minipage}[c]{0.4\textwidth}
        \centering
        \input{supplement_figures/Spherical_cavity_modeling}
    \end{minipage}

    \caption{Modeling of MS cavities. Once the MS in the planar configuration exhibits the necessary response it is wrapped to form cylindrical (left) and spherical (right) cavities. The latter is realized using a ring-based geodesic tiling algorithm.}
    \label{fig:cavity_modeling}
\end{figure}

Once the MS design problem is solved, i.e. once the MS in planar configuration exhibits the required response, it becomes necessary to wrap the MS to form the cavity, as shown in Fig.S\ref{fig:cavity_modeling}. The impedance expressions derived for planar geometries remain generally valid provided that the MS cells and periods are sub-wavelength and smaller than the local radius of curvature \cite{Padooru_2012}. The more homogeneous the MS is, the more closely the cavity approaches ideal behavior \cite{brugnolo2025,Padooru_2012}.

The technique used to form the cavity must be evaluated on a case-by-case basis, depending on the specific geometry of the unit cells and of the cavity itself. In the present case, owing to the compatibility of the structures, cylindrical and toroidal cavities were formed using unit cells with similar geometries and alignment, arranged along the corresponding surfaces with lattice constant $d$. For the sphere, particles were distributed over the spherical surface using a ring-based geodesic tiling algorithm. The polar angle was sampled with an angular step $\varDelta \theta=d/r_\mathrm{s}$, while the number of elements on each $h$-th ring was chosen according to the local circumference, $N_h \approx 2\pi r_\mathrm{s} \sin(\theta_h)/d$, to approximately preserve the lattice constant $d$. Adjacent rings were staggered by half an azimuthal step to improve the spatial uniformity of the distribution. The resulting MS cavity is shown on the right of Fig. S\ref{fig:cavity_modeling}. Finally, the cylindrical MS cavity supporting extreme field localization in the central pillar was designed by sweeping the two diameters, $a$ and $b$, of the elliptical cross-section of the unit cell until the desired resonance was excited.

\label{sec:Cav_modelling}

